\documentclass[letter]{aa}     %
\newif\ifDraft

\usepackage{graphicx}
\usepackage{txfonts}
\usepackage{lipsum}
\usepackage{subcaption}         %
\usepackage{lscape}             %
\usepackage{placeins}           %
\usepackage{amsmath}                                
\usepackage{amssymb}                                
\usepackage{bm}                                

\def\xbar{x_\mathrm{bar}}
\def\ybar{y_\mathrm{bar}}

\usepackage[colorlinks, citecolor=blue, linkcolor=blue, urlcolor=blue]{hyperref}

\begin{document}

\title{Galactic bar vertical breathing in \textit{Gaia} DR4}
\titlerunning{Galactic bar vertical breathing in \textit{Gaia} DR4}

\author{Tetsuro Asano\inst{1,2,3}
	\and Daisuke  Kawata\inst{4,5}
	\and Natsuki Funakoshi \inst{4,6}
	\and Teresa  Antoja\inst{1,2,3}
	\and Victor P. Debattista\inst{7}
       }

\institute{Departament de F\'isica Qu\`antica i Astrof\'isica (FQA), Universitat de Barcelona (UB), c. Mart\'i i Franqu\`es, 1, 08028 Barcelona, Spain\\
  \email{asano@fqa.ub.edu}
  \and
  Institut de Ci\`encies del Cosmos (ICCUB), Universitat de Barcelona (UB), c. Mart\'i i Franqu\`es, 1, 08028 Barcelona, Spain
  \and
  Institut d’Estudis Espacials de Catalunya (IEEC), c. Gran Capit\`a, 2-4, 08034 Barcelona, Spain
	\and
	Space and Climate Physics, Mullard Space Science Laboratory, University College London, Holmbury St. Mary, Dorking, Surrey, RH5 6NT, UK
	\and
	National Astronomical Observatory of Japan, Mitaka-shi, Tokyo 181-8588, Japan
	\and
	Division of Astrophysics, Department of Physics, Lund University, Box 118, 221 00 Lund, Sweden
    \and
    Jeremiah Horrocks Institute, University of Lancashire, Preston, PR1 2HE, UK
}
\date{Received 30 September 20XX}

\abstract
{Non-axisymmetric structures in the Galactic disc, such as spiral arms and the bar, excite breathing motions, that is, vertical compression and expansion of the disc about the Galactic mid-plane. %
}
{The improved astrometry of the fourth \textit{Gaia} data release (DR4) allows us to investigate the breathing structure in the inner Galaxy, where the perturbation from the bar dominates. We investigate breathing motions in the inner Galaxy in relation to the Galactic bar.}
{We mapped breathing velocities in the bar region using a six-dimensional phase-space sample from \textit{Gaia} DR4 and compared the resulting maps with those from an $N$-body simulation of a barred galaxy.}
{In the long bar, outside the X-shaped structure, we find expansion on the leading side of the bar and compression on the trailing side. Within the X-shaped structure, the breathing motion reverses sign. The compressing region on the trailing side extends beyond the bar end and traces a trailing spiral feature. The $N$-body model shows similar sign reversals along the bar. A comparison between the data and the model suggests that the reversals reflect the X-shaped structure.}
{We present the first map of bar-driven breathing velocities from full six-dimensional phase-space data. The breathing motions in the inner Galaxy are directly related to the bar, and they reveal its structure. We estimate the half-lengths of the long bar and the X-shaped bulge to be $\sim 4.5$~kpc and $\sim 2$~kpc, respectively.
Breathing motions therefore have the potential to constrain the bar's resonances and mass distribution.}


   \maketitle
\nolinenumbers

\section{Introduction}\label{sec:intro}
The Milky Way (MW) disc exhibits breathing motions, that is, coherent vertical compression and expansion about the Galactic mid-plane.
Early evidence for these motions came from north--south differences in stellar kinematics in ground-based spectroscopic survey data \citep{2012ApJ...750L..41W, 2013MNRAS.436..101W, 2013ApJ...777L...5C}, and \textit{Gaia} astrometry \citep{2016A&A...595A...1G} has enabled them to be mapped across a wider area of the disc with much higher precision \citep[e.g.][]{2018A&A...616A..11G, 2023A&A...674A..37G, 2018MNRAS.475.2679C, 2020MNRAS.491.2104W,2020A&A...634A..66L, 2022MNRAS.511..784G, 2022A&A...668A..95W, 2022MNRAS.516L...7H,2023A&A...678A.111A, 2024MNRAS.529L...7A}.

Because breathing motions cannot arise in an equilibrium axisymmetric disc, they must be excited by internal or external perturbations.
Satellites or dark matter subhaloes can excite them \citep{2014MNRAS.440.1971W}, but analytical calculations by \citet{2022ApJ...935..135B, 2023ApJ...952...65B} predict that direct perturbations of known MW satellites, such as the Sagittarius dwarf galaxy, cannot excite sufficiently strong breathing motions in the solar neighbourhood and the inner disc.
Internal non-axisymmetric structures are therefore more plausible drivers.
Using $N$-body simulations, \citet{2014MNRAS.443L...1D} demonstrated that spiral arms induce breathing motions through differences in the vertical gravitational field between arm and inter-arm regions.
This scenario is supported by other analytical and numerical studies \citep{2014MNRAS.440.2564F, 2016MNRAS.457.2569M, 2016MNRAS.461.3835M, 2022MNRAS.517L..55K, 2022MNRAS.516.1114K, 2024MNRAS.529L...7A, 2025A&A...700A.109A}.

The Galactic bar is also expected to drive breathing motions \citep{2014MNRAS.440.1971W, 2015MNRAS.452..747M, 2016MNRAS.461.3835M, 2022MNRAS.517L..55K, 2023MNRAS.524.6331L,2024A&A...683A..47G, 2025MNRAS.543.2159C}.
Inside corotation, stars rotate faster than the bar and stream through it, entering from the trailing side and leaving from the leading side. As they enter the dense bar, the stronger vertical restoring force compresses them towards the mid-plane, and as they leave, the force weakens and they expand, in the same way as for spiral arms \citep{2014MNRAS.443L...1D}. 
However, no observational evidence for bar-driven breathing has been reported so far, because previous measurements were largely confined to within a few kpc of the Sun, where the effect of the bar on vertical motions is weak \citep{2015MNRAS.452..747M}.
In the inner Galaxy, where the bar dominates the non-axisymmetric potential, breathing motions directly related to the bar should be observable with the proper data.

The fourth \textit{Gaia} data release \citep[DR4;][]{2026arXiv261206191G}, based on the first 66 months of the survey, has just been published.
Compared with DR3 \citep{2023A&A...674A...1G}, the precisions of parallaxes and proper motions have improved by factors of about $\sqrt{2}$ and $2\sqrt{2}$, respectively, and the radial velocity sample extends to $G_\mathrm{RVS}\sim16$.
These improvements make it possible to map the detailed kinematics of stars in a large region of the disc \citep{Funakoshi2026,Poggio2026}, including the bar region.
Using \textit{Gaia} DR4 data, \citet{2026arXiv261136839W} recently found a signature of bar-driven breathing as a north--south asymmetry in the latitudinal proper motion, whose longitudinal variation agrees with that in their $N$-body simulation of a barred galaxy.

In this Letter, we report more detailed breathing structure in the bar region using a six-dimensional phase-space sample from \textit{Gaia} DR4 and compare it with an $N$-body model of a MW-like disc galaxy.
Sect.~\ref{sec:data} describes the data and the simulation, Sect.~\ref{sec:results} presents the results, and Sect.~\ref{sec:conclusions} provides the conclusions.

\section{Data}\label{sec:data}
\subsection{\textit{Gaia} DR4}
We selected stars from the \textit{Gaia} DR4 catalogue \citep{2026arXiv261206191G} using the following criteria.
Each star had to have a radial velocity measurement and a radial velocity uncertainty below $5\,\mathrm{km\,s^{-1}}$.
We also required the goodness-of-fit (\texttt{astrometric\_gof\_al}) to be below 3 and the unreliable astrometry flag (\texttt{unreliable\_astrometry}) to be set to false.
For each star, we corrected the parallax bias using the value of \texttt{tentative\_parallax\_bias} in the main source catalogue \citep{Lindegren2026}.
We then estimated the distance from the corrected parallax and the parallax uncertainty using the method of \citet{2025arXiv250516588W}.
We adopted the 50th percentile of the posterior distance distribution as our distance estimate ($d$) and half the difference between the 84th and 16th percentiles as its uncertainty ($\sigma_d$).
For the main analysis, we retained only stars with a relative distance uncertainty of $\sigma_d/d < 0.1$, leaving 29\,067\,131 stars.

To transform the heliocentric coordinates to Galactocentric coordinates, we adopted a distance of $R_0=8.277$~kpc from the Sun to the Galactic centre (GC) \citep{2022A&A...657L..12G}, a height of $z_0=20.8$~pc for the Sun above the Galactic mid-plane \citep{2019MNRAS.482.1417B}, and a solar velocity of $(U_\odot, V_\odot+v_c, W_\odot) = (9.3, 251.5, 8.59)\,\mathrm{km\,s^{-1}}$ \citep{2020ApJ...892...39R, 2022A&A...657L..12G}.

\subsection{$N$-body simulation}
Our $N$-body simulation of a barred galaxy is a rerun of the fiducial MW model of \citet{2019MNRAS.482.1983F}.
The model consists of a live stellar disc, a classical bulge, and a dark matter halo.
The stellar disc is initially exponential in radius and isothermal in the vertical direction, with a scale length of $R_d=2.3$~kpc, a scale height of $z_d=0.2$~kpc, and a total mass of $M_d=3.6\times10^{10}~M_\odot$.
The classical bulge follows a Hernquist profile \citep{1990ApJ...356..359H} with a scale length of $r_b=0.75$~kpc and a total mass of $M_b=5.4\times10^{9}~M_\odot$.
The dark matter halo follows a Navarro--Frenk--White profile \citep{1997ApJ...490..493N} with a scale length of $r_h=10$~kpc and an enclosed mass of $M_h\sim9\times10^{11}~M_\odot$ at $r=200$~kpc.
We set the rotation fraction to 0.8, so that 80\% of the halo particles are on prograde orbits relative to the disc.
The model consists of 5.1 billion equal-mass particles, each of mass $\sim180~M_\odot$.
We evolved the model for $\sim8$~Gyr using the \texttt{Bonsai} code \citep{2012JCoPh.231.2825B, 2014hpcn.conf...54B}.
We used the final snapshot for the comparison with the \textit{Gaia} data.

\section{Results}\label{sec:results}
\subsection{Breathing motions in the \textit{Gaia} DR4 data}
To examine the effect of the bar, we mapped the breathing motion in the inner Galaxy in a face-on view.
We divided the $x$--$y$ plane into $0.25~\mathrm{kpc}\times0.25~\mathrm{kpc}$ bins. In each bin, we defined the breathing velocity as the difference between the median vertical velocities above and below the Galactic mid-plane,
\begin{align}
v_\mathrm{breath} \equiv \operatorname{Med}(v_z)(z_\mathrm{min} < z < z_\mathrm{max})
- \operatorname{Med}(v_z)(-z_\mathrm{max} < z < -z_\mathrm{min}),
\end{align}
where $z_\mathrm{min}$ and $z_\mathrm{max}$ are the lower and upper limits on $|z|$ and $\operatorname{Med}(v_z)$ denotes the median vertical velocity in the specified $z$ interval.
We estimated the uncertainty in $v_\mathrm{breath}$ as
\begin{align}
\sigma_\mathrm{breath}=
\sqrt{
	\frac{\pi}{2}\left[
		\frac{\sigma_z^2(z_\mathrm{min} < z < z_\mathrm{max})}{N(z_\mathrm{min} < z < z_\mathrm{max})}
    + \frac{\sigma_z^2(-z_\mathrm{max} < z < -z_\mathrm{min})}{N(-z_\mathrm{max} < z < -z_\mathrm{min})}
\right]},
\end{align}
where $N$ is the number of stars in the specified $z$ interval within the bin and $\sigma_z=1.482\,\mathrm{MAD}(v_z)$ is the corresponding vertical velocity dispersion estimated from the median absolute deviation (MAD).
We set $z_\mathrm{min}=0.5$~kpc and  $z_\mathrm{max}=1.5$~kpc, and used $x$--$y$ bins containing at least 10 stars in each of the two layers.
We excluded stars at $|z|<0.5$~kpc because heavy extinction near the mid-plane limits the coverage of the bar region, and set the upper limit to select stars in the disc and the bulge region.
Appendix~\ref{appendix:gaia_additional_figures} shows maps for other $z$ intervals.
We smoothed the $v_\mathrm{breath}$ map using a Gaussian kernel with $h_\mathrm{smooth}=0.2~\mathrm{kpc}$, weighting each bin by $1/\sigma^2_\mathrm{breath}$.

The left panel of Fig.~\ref{fig:gaia_breath} shows the resulting breathing velocity map in the $x$--$y$ plane.
Negative breathing velocities (blue) indicate compression, and positive velocities (red) indicate expansion.
The black contours show the projected density of the analytic fit by \citet{2022MNRAS.514L...1S} to the made-to-measure (M2M) bar model of \citet{2017MNRAS.465.1621P}, as implemented in \texttt{Agama} \citep{2019MNRAS.482.1525V}.
We oriented the model so that the major axis of the bar makes an angle of $30^\circ$ with the Sun--GC line.
The black arrows mark the $\xbar$ and $\ybar$ axes, which run along the major and minor axes of the bar model, respectively.

At the bar end ($\xbar \sim -4$~kpc), we find expansion on the leading side ($\ybar > 0$) and compression on the trailing side ($\ybar < 0$).
Further inside the bar region, the breathing motion changes sign.
On the $\ybar <0$ side, compression inside the bar region extends from $\xbar \sim -4$ to $-2$~kpc and changes to expansion between $\xbar \sim -2$ and $-1$~kpc.
In the innermost region ($|\xbar| \lesssim 1$~kpc), there are hints of a further transition, with compression at $\xbar < 0$ and expansion at $\xbar > 0$.
On the $\ybar > 0$ side, the motion changes from expansion to compression at $\xbar \sim -2.5$~kpc.

The region of compression on the trailing side extends beyond the bar end and traces a trailing spiral.
We identified part of this feature in the \textit{Gaia} DR3 data \citep{2024MNRAS.529L...7A}. The DR4 map shows that it is connected to the bar end.
Its location coincides with the proposed position of the Norma arm \citep[e.g.][]{2014A&A...569A.125H,Davis2026}. We will examine this possible association in a subsequent paper (Funakoshi et al.\ in prep.).

The right-hand panels of Fig.~\ref{fig:gaia_breath} show the median $v_z$ in the $\xbar$--$z$ plane for $0<\ybar/\mathrm{kpc}<1$ (upper panel) and $-1<\ybar/\mathrm{kpc}<0$ (lower panel).
We used $0.2~\mathrm{kpc}\times0.2~\mathrm{kpc}$ bins and masked those containing fewer than 10 stars.
To highlight the breathing motions, we smoothed the maps separately above and below the mid-plane using a Gaussian kernel of width 0.2~kpc, weighting each bin by $N/\sigma_z^2$, which is proportional to the inverse of the estimated variance of the median vertical velocity.

In the upper panel ($\ybar > 0$), expansion dominates at $\xbar \lesssim -2$~kpc. The vertical velocity $v_z$ is generally positive above the mid-plane and negative below it, although regions of compression are visible at large $|z|$ around $\xbar=-4$~kpc.
Towards the GC, $v_z$ reverses sign on both sides of the mid-plane at $\xbar \sim -2$~kpc, marking the transition to compression.
In the lower panel ($\ybar < 0$), the transition is in the opposite direction. We find compression from $\xbar \sim -4.5$ to $-2$~kpc and expansion further towards the GC.
The sign of $v_z$ changes from negative to positive near $\xbar=-1$~kpc below the mid-plane, but no corresponding reversal is apparent above it. Still, the overall breathing motion shows compression in this region as indicated in the left panel. 

The black contours in both panels show the unsharp-masked density of the M2M-based bar model \citep{2017MNRAS.465.1621P, 2022MNRAS.514L...1S}.
In both slices, the transition of the breathing phase at $\xbar \sim -2$~kpc appears to coincide with the edge of the X-shaped bulge.
We next examine this possible connection using the $N$-body simulation.

\subsection{Comparison with the $N$-body simulation}
Figure~\ref{fig:mwa_breath} shows the corresponding maps for the $N$-body model.
As in the \textit{Gaia} data, the breathing velocity changes sign along the bar.
On the near trailing side ($\xbar < 0$, $\ybar < 0$), the motion changes from compression to expansion and then back to compression towards the GC.
Similar transitions occur in the other quadrants. The face-on map in Fig.~\ref{fig:mwa_breath} suggests approximate symmetry about both bar axes, with $v_\mathrm{breath}(\xbar,\ybar) \approx -v_\mathrm{breath}(-\xbar,\ybar) \approx -v_\mathrm{breath}(\xbar,-\ybar) \approx v_\mathrm{breath}(-\xbar,-\ybar)$.
Although the data do not fully cover the bar region, the observed breathing appears consistent with this symmetry.

\begin{figure*}
	\begin{center}
		\includegraphics[width=0.8\hsize]{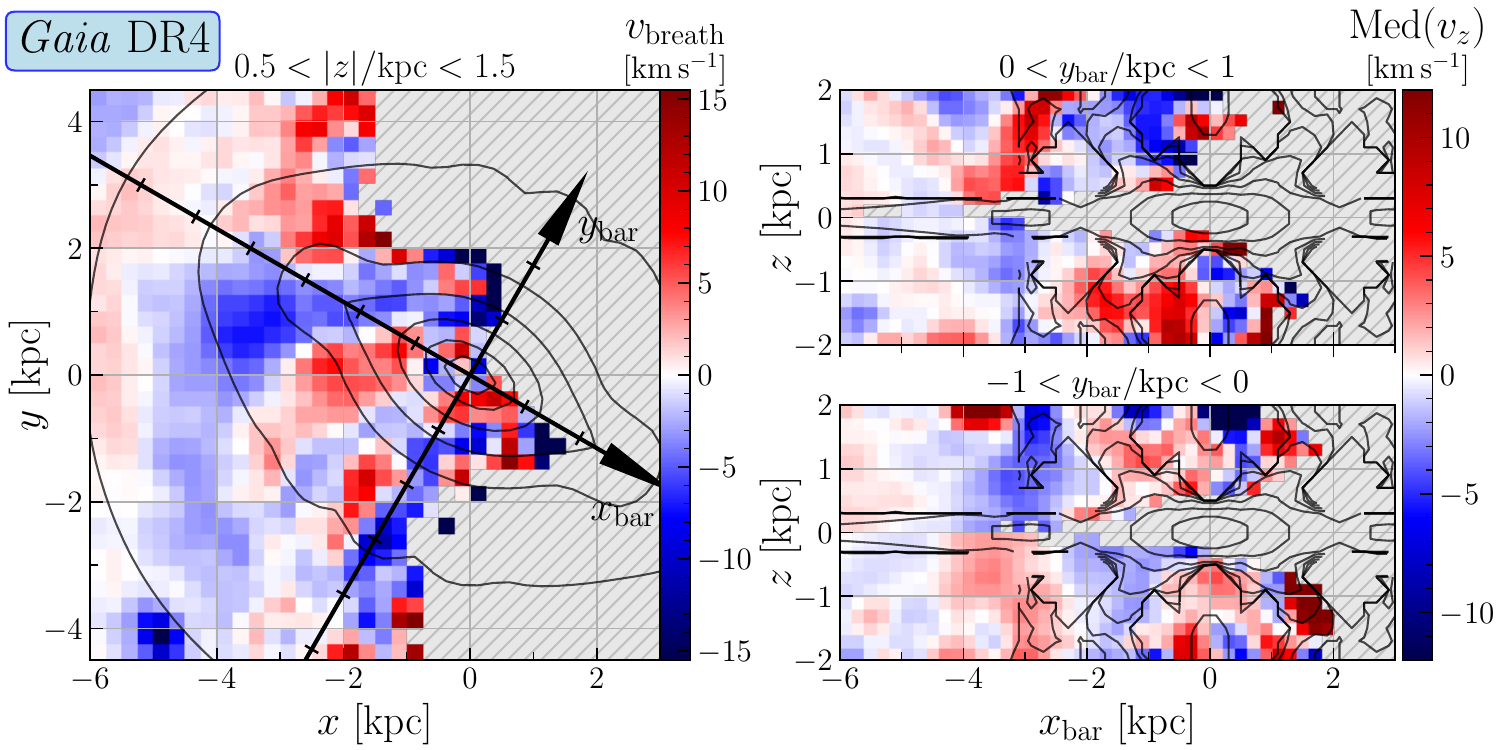}
		\caption{\textit{Left:} Breathing velocity map from \textit{Gaia} DR4. The colour scale shows the smoothed breathing velocity for $0.5<|z|/\mathrm{kpc}<1.5$. The black contours show the projected density of the MW bar model \citep{2017MNRAS.465.1621P, 2022MNRAS.514L...1S}. The black arrows mark the $\xbar$ and $\ybar$ axes, which lie along the major and minor axes of the bar, respectively. The major axis makes an angle of $30^\circ$ with the Sun--GC line.
			\textit{Right:} Maps of the median vertical velocity in the $\xbar$--$z$ plane for $0<\ybar/\mathrm{kpc}<1$ (upper panel) and $-1<\ybar/\mathrm{kpc}<0$ (lower panel). The black contours show the unsharp-masked density of the bar model.}
		\label{fig:gaia_breath}
	\end{center}
\end{figure*}

\begin{figure*}
	\begin{center}
		\includegraphics[width=0.8\hsize]{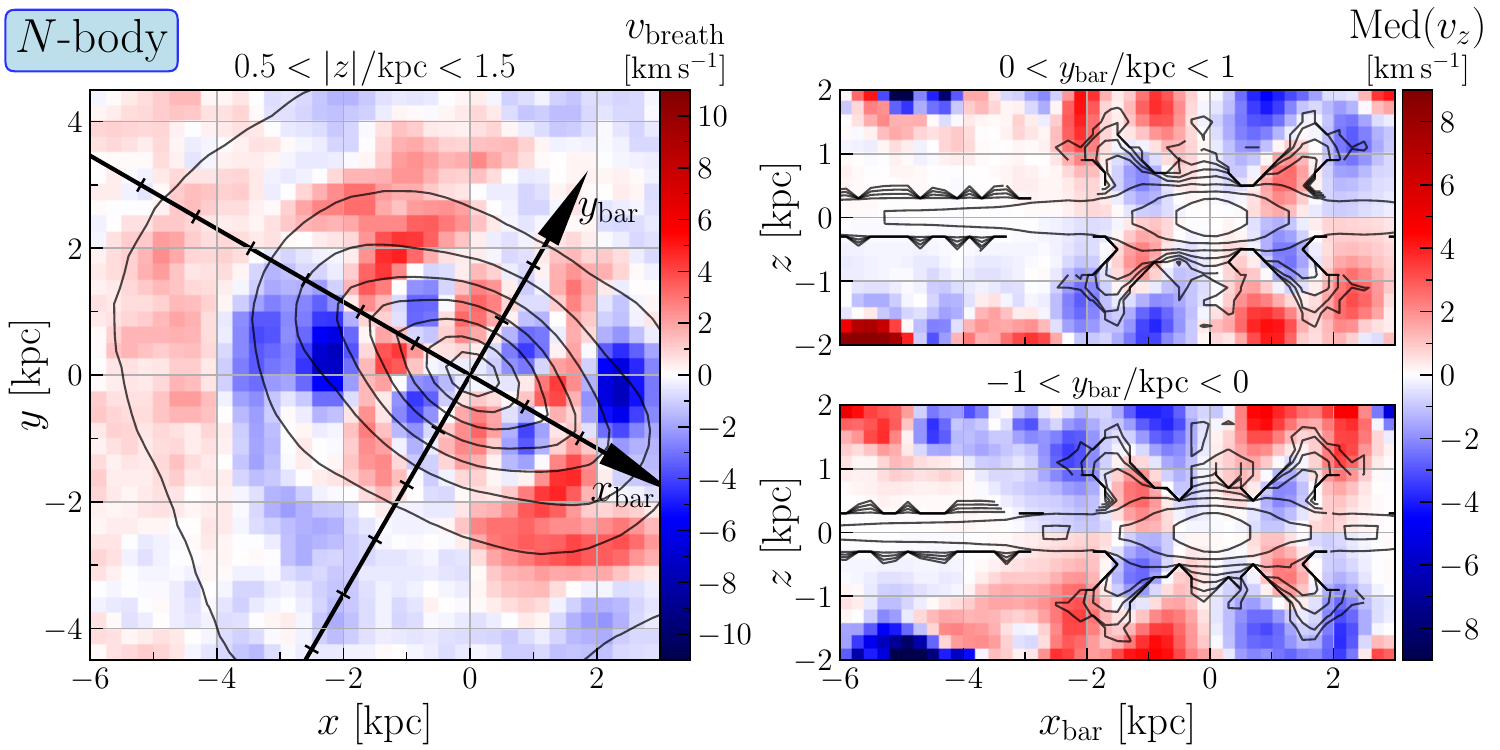}
		\caption{Face-on map of the breathing velocity for $0.5<|z|/\mathrm{kpc}<1.5$ (left) and side-on maps of the median vertical velocity (right) in the $N$-body model. The side-on maps cover the same $\ybar$ intervals as in Fig.~\ref{fig:gaia_breath}.
			In the left panel, black contours show the surface density on a logarithmic scale. In the right-hand panels, black contours show the unsharp-masked density of the model.
		}
		\label{fig:mwa_breath}
	\end{center}
\end{figure*}

The side-on velocity maps also resemble those derived from the \textit{Gaia} data.
In the left half of the lower panel ($\xbar < 0$, $\ybar < 0$), the region outside the X-shaped structure shows compression, with $v_z<0$ above the mid-plane and $v_z>0$ below it.
Inside the X-shaped structure, the signs reverse, indicating expansion. This expansion corresponds to positive $v_\mathrm{breath}$ in the same quadrant of the face-on map at $-2 < \xbar/\mathrm{kpc} < -1$ in the left panel, where the X-shaped structure is most prominent in the side-on map.
The velocity reversals thus coincide spatially with the X-shaped structure, suggesting a link between this structure and the breathing motions in the long bar. 
The transition of the breathing phase at the edge of the X-shaped structure and the outer extent of the bar-induced breathing mode in the \textit{Gaia} data are remarkably consistent with the $N$-body simulation. Based on these positions in the lower right panel of Fig.~\ref{fig:gaia_breath}, we estimate the size of the X-shaped structure of the bar of the MW to be $\sim2$~kpc and the half-length of the long bar to be $\sim4.5$~kpc. 

The $N$-body simulation also shows a further phase change at $|\xbar|\sim1$~kpc, inside the X-shaped structure, which is likely related to its thinner, highest-density part. Because the X-shaped structure is thought to be supported by orbits trapped around the vertical resonance, such phase changes may trace the vertical turning points of these orbits, and could therefore constrain the orbital structure of the X-shaped structure. In the \textit{Gaia} data, this inner transition is only hinted at, in the nearest quadrant of the bar ($\xbar<0$ and $\ybar<0$; Fig.~\ref{fig:gaia_breath}).


\section{Conclusions}\label{sec:conclusions}
Using the full six-dimensional phase-space information from \textit{Gaia} DR4, we have presented the first map of stellar breathing velocities in the Galactic bar region.
A comparison with the $N$-body simulation suggests that the observed breathing pattern reflects the structure of the bar.
The estimated half-lengths of the long bar ($\sim4.5$~kpc) and the X-shaped bulge ($\sim2$~kpc) are broadly consistent with previous estimates \citep[e.g.][]{2015MNRAS.450.4050W, 2016AJ....152...14N}.
We expect that breathing motions will provide useful constraints on the dynamical structure of the bar.
Since the locations and amplitudes of the breathing phase transitions are expected to depend on the bar's resonances and vertical forcing, breathing motions are a promising way to constrain the pattern speed and mass distribution of the bar, which we will investigate in future work.

\begin{acknowledgements}
This work has made use of data from the European Space Agency (ESA) mission
{\it Gaia} (\url{https://www.cosmos.esa.int/gaia}), processed by the {\it Gaia}
Data Processing and Analysis Consortium (DPAC,
\url{https://www.cosmos.esa.int/web/gaia/dpac/consortium}). Funding for the DPAC
has been provided by national institutions, in particular the institutions
participating in the {\it Gaia} Multilateral Agreement.
This research used computational resources of Pegasus provided by Multidisciplinary Cooperative Research Program in Center for Computational Sciences, University of Tsukuba.
TA acknowledges the support of the JSPS overseas research fellowship.
TA and TA acknowledge the Project PID2024-160244NB-I00 funded by MICIU/AEI /10.13039/501100011033 and by FEDER, UE, and the Institute of Cosmos Sciences University of Barcelona (ICCUB, Unidad de Excelencia `Mar\'{\i}a de Maeztu’) through grant CEX2019-000918-M. DK and NF acknowledge MWGaiaDN, a Horizon Europe Marie Sk\l{}odowska-Curie Actions Doctoral Network funded under grant agreement no. 101072454 and also funded by UK Research and Innovation (EP/X031756/1). NF acknowledges financial support from the Wenner-Gren Foundation (grant Nos.\ \mbox{FT2025-0009} and \mbox{WUP2026-0005}).
\end{acknowledgements}

   \bibliographystyle{aa} %
	 \ifDraft
   	\bibliography{export-bibtex, export-bibtex-1, others} %
	 \else
   	\bibliography{extracted}
	 \fi

\begin{appendix}
\onecolumn
\section{Additional figures from the \textit{Gaia} data}\label{appendix:gaia_additional_figures}
\begin{figure}[h!]
	\begin{center}
		\includegraphics[width=\hsize]{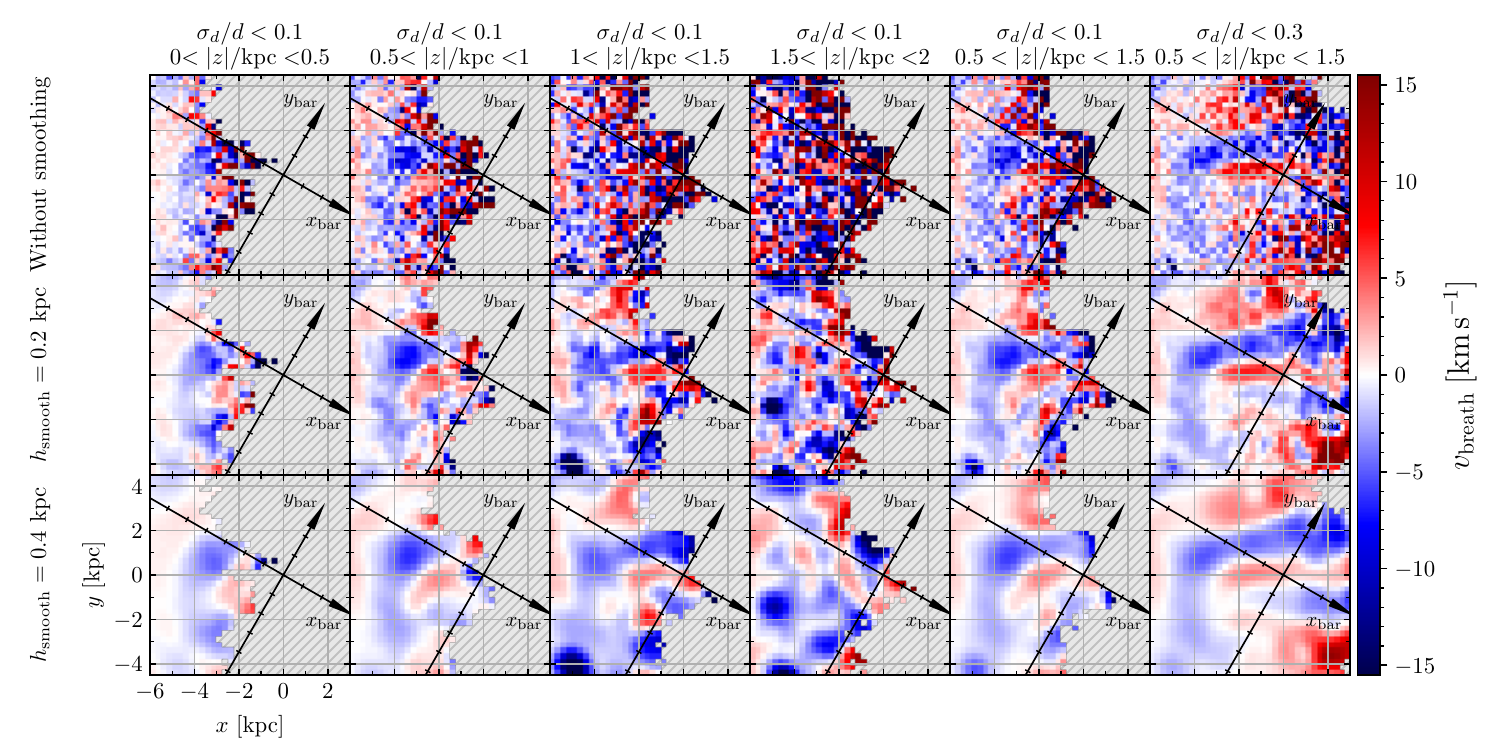}
		\caption{Breathing velocity maps from \textit{Gaia} DR4 in the $x$--$y$ plane for different selections. The cut on the distance uncertainty and the $|z|$ interval are given at the top of each column. The top row shows maps without smoothing, while the middle and bottom rows show maps smoothed with Gaussian kernels of $h_\mathrm{smooth}=0.2$ and 0.4~kpc, respectively. The black arrows mark the $\xbar$ and $\ybar$ axes as in Fig.~\ref{fig:gaia_breath}.}
		\label{fig:appendix_gaia}
	\end{center}
\end{figure}

Figure~\ref{fig:appendix_gaia} shows breathing velocity maps from the \textit{Gaia} DR4 data for different $|z|$ intervals, smoothing scales, and distance-uncertainty cuts.
The first four columns show the maps for $|z|$ intervals of 0.5~kpc width from $|z|=0$ to 2~kpc, and the fifth column shows the interval $0.5<|z|/\mathrm{kpc}<1.5$ adopted in the main text, all for stars with $\sigma_d/d<0.1$.
The sixth column shows the same $|z|$ interval as the fifth column but for $\sigma_d/d<0.3$.
The top row shows the maps without smoothing, and the middle and bottom rows show those smoothed with Gaussian kernels of $h_\mathrm{smooth}=0.2$ and 0.4~kpc, respectively.

The main features described in Sect.~\ref{sec:results}, such as the transition of the breathing phase at $\xbar \sim -2$~kpc, are seen regardless of the smoothing scale.
Close to the mid-plane ($|z|<0.5$~kpc), the coverage of the bar region is limited because of heavy extinction.
At $|z|>1.5$~kpc, the maps become noisier because of the smaller number of stars per bin.
The relaxed distance cut extends the coverage to the far side of the bar. However, the structures become elongated along the line of sight, making it difficult to infer the intrinsic breathing structures.

\end{appendix}
\end{document}